# Title: Josephson Solitonic Insulator in $Tl_2Ba_2CuO_{6+\delta}$

**Authors:** Linus Holeschovsky[1], Ayanesh Maiti[1,2,3], Fabian Vetter[1], Sven Badoux[4], Dorothee Herrmann[1], Caitlin M. Duffy[4], Michele Buzzi[1], David Vignolles[4], Takeyasu Nishio[5], Tetsuya Nakamura[5], Cyril Proust[4], Shimpei Ono[5], Seunghyun Khim[2], Andreas W. Rost[3], Vadim B. Geshkenbein[6], Andrew P. Mackenzie[2,3]*, Carsten Putzke[1]*, Philip J. W. Moll[1,5]*

**Affiliations:**

[1]Max Planck Institute for the Structure and Dynamics of Matter; 22761 Hamburg, Germany.

[2]Max Planck Institute for Chemical Physics of Solids; 01187 Dresden, Germany.

[3]School of Physics and Astronomy, University of St Andrews; KY16 9SS St Andrews, UK.

[4]Laboratoire National des Champs Magnétiques Intenses, CNRS-INSA-UJF-UPS; 31400 Toulouse, France.

[5]International Center for Synchrotron Radiation Innovation Smart, Tohoku University; 980-8572 Sendai, Japan.

[6]Institute for Theoretical Physics, ETH Zurich; CH-8093 Zurich, Switzerland.

*Corresponding author. Email: andy.mackenzie@cpfs.mpg.de; carsten.putzke@mpsd.mpg.de; philip.moll@mpsd.mpg.de

**Abstract:** Superconductivity owes its name to its most celebrated property, electric currents that flow without loss. Here we report the opposite, an insulator-like behavior in the cuprate $Tl_2Ba_2CuO_{6+\delta}$ in which the dc resistance rises on cooling below $T_c$ up to twenty times its value at $T_c$. The effect appears only under magnetic fields aligned within 0.2° of the $CuO_2$ planes, and a small misalignment restores zero resistance. This Josephson solitonic insulator state arises because the motion of core-less Josephson vortices, phase solitons of the layered superconductor, unwinds the superconducting phase more effectively than scattering relaxes normal-state currents, and is damped only by the few quasiparticles that survive pairing. Such a highly dissipative yet phase-coherent state fills a conceptual gap among dissipative superconductors.

# Main Text:

Among correlated states, superconductivity remains uniquely captivating because it brings the world of quantum mechanics to everyday length scales. Its robust, macroscopic phase coherence gives rise to its most striking property, dissipationless transport of electric currents over arbitrary distances. This differentiates it from all other forms of transport, be it a stirred cup of coffee, an electric current in a circuit, or a moving crowd of people, all of which relax towards a state at rest when external forces are removed. Yet superconductivity reconfigures the low-energy electronic spectrum entirely, which leads to the question whether it eliminates all steady-state (dc) resistance, or whether new kinds of loss mechanisms with no normal-state counterpart may emerge. Dissipative superconductors imply a loss of phase rigidity and thus are key to our understanding of their phase dynamics. The first such state discovered is due to vortex motion. Bardeen and Stephen showed that the electric fields associated with the motion of magnetic flux lead to the well-known flux-flow resistance $\rho(H) = \rho_n H/H_{c2}$ in the absence of pinning (*1*). Its energy loss is mediated by quasiparticles in the vortex core on the timescale of their normal-state scattering, which ties the vortex-flow resistance to the normal-state resistivity $\rho_n$ and implicitly bounds it from above. More generally, the normal-state resistance is a natural upper bound for any dissipative process that creates unpaired quasiparticles at the expense of the order parameter, as the quasiparticles conduct and scatter at their usual rates encoded in $\rho_n$. Most superconducting states therefore dissipate, if they dissipate at all, at dc resistances lower than the normal-state value.

In this paper, we report a large out-of-plane resistance in the cuprate $Tl_2Ba_2CuO_{6+\delta}$ (Tl2201) under precisely aligned in-plane magnetic fields, which is characterized by an insulating temperature dependence greatly exceeding the normal-state resistance (Fig. 1). We associate this remarkable enhancement with the weakly damped flow of core-less Josephson vortices in this exceptionally clean cuprate. Tl2201 is a single-layer tetragonal cuprate in which the hole doping is set by interstitial oxygen within the Tl-O double layers, and this spatial separation of the dopants leaves the conducting $CuO_2$ sheets almost free of disorder (*2*, *3*). The resulting long mean free path of 620 Å makes it the only overdoped cuprate in which angle-dependent magnetoresistance oscillations and quantum oscillations resolve the Fermi surface directly (*4–6*). Its transport is highly anisotropic, with $\rho_c/\rho_{ab}$ = 2800–4000 for overdoped samples (*7*), and accordingly intrinsic Josephson junction physics emerges, as in many other cuprates (*8*). Crucially for the present work, Tl2201 exhibits metallic transport along all three directions, setting it apart from more canonical intrinsic Josephson systems such as $Bi_2Sr_2CaCu_2O_{8+\delta}$ (BSCCO) with insulator-like interlayer resistance in the normal state (*9*).

Controlled measurements of the out-of-plane resistance in Tl2201 are challenging. The crystals grow as platelets usually thinner than 40 µm, and conventional contacting with conductive adhesives leaves the current path poorly defined. We apply focused-ion-beam milling to carve four-terminal transport structures directly from bulk crystals (*7*) (Fig. 1D). This method has a long history of pioneering experiments in cuprates (*10–12*), yet it has also been associated with ion-beam-induced material damage. Recent breakthroughs in cryogenic Xe-based FIB machining have achieved structures with crystalline quality matching that of the bulk (*7*), as cryogenic fabrication limits diffusion of interstitial oxygen and defects while Xe beams eliminate the issue of Ga diffusion. For the structures considered here, X-ray diffraction and HAADF-STEM match the results from bulk crystals, and additional X-ray absorption mapping reveals a homogeneous oxygen distribution (fig. S1). Together these analyses demonstrate that the crystalline quality of Tl2201 remains unaltered, which is well confirmed by the transport experiments.

The interlayer resistivity of an overdoped microstructure with $T_c$ = 85 K is $\rho_c = 1.3$ Ω cm at room temperature, which gradually decreases upon cooling, exposing its metallic transport character in the interlayer direction down to 0.7 Ω cm at $T_c$ (Fig. 1A). This temperature dependence mirrors the metallic behavior in the in-plane direction. A sharp transition, 1.7 K wide, leads into a robust zero-resistance state. These measurements match well with previous bulk data (*4*, *13*, *14*), further supporting the pristine nature of the structures.

Magnetic fields suppress the superconducting transition in the usual way when roughly aligned with the $CuO_2$ planes (out-of-plane field angle θ ≈ 1.5°) as the transition broadens and shifts $T_c$ from 85 K towards 60 K at 18 T, with robust zero resistance at any field value applied (Fig. 1A). This fully matches expectations since the in-plane upper critical field extrapolates to about $H_{c2}$(0 K) ≈ 150 T (fig. S2A) (*15*), a scale typical of in-plane critical fields in cuprates (*16*, *17*) and far beyond the fields applied here. Yet a dramatically different behavior appears when the field is aligned with the planes to within ±0.2° (Fig. 1C). In this narrow window the flux-flow resistance of the micrometer-sized device rises from below the 0.5 mΩ noise floor to 16 kΩ, at least seven orders of magnitude. The state has an opposite temperature dependence that turns upward and keeps rising on cooling (Fig. 1B). It reaches ten times its value at $T_c$ and five times its room-temperature value. Cooling a metal through its superconducting transition thus produces, in this geometry, an insulating temperature dependence. We use the term insulator in this sense, for a resistance that rises sharply on cooling and exceeds that of the normal state, even though it does not diverge.

The inverted character of this state is also evident in the current–voltage characteristics (Fig. 1E). On cooling, the characteristic increasingly bends downward: the differential resistance decreases as the current increases (fig. S3). Usually, the opposite occurs, as a larger current kinetically weakens superconductivity and raises the resistance. This is consistent with the inverted relation between superconductivity and resistance, while Joule heating, which also lowers the resistance in this regime, contributes at the highest currents. At the lowest currents, in turn, a small but finite critical current holds the vortex lattice in place (fig. S4). Between these two limits lies the linear flux-flow response, which we capture by the maximum of $V/I$ along each characteristic. This quantity requires no choice of current and, owing to the finite critical current, lies below the slope of the linear flux-flow branch, the standard measure of flux flow (*18*). It thus provides a conservative estimate of the flux-flow resistivity (Materials and Methods).

The magnetic field sets the scale of the dissipation, which rises steadily up to 18 T (Fig. 2C). Well below the upper critical field, the superconducting order is barely weakened and the main role of the field is to set the number of vortices. The dissipation thus grows with their density, and the resistance never saturates within the accessible field range.

The dissipation lies far beyond conventional flux flow, whose resistance $\rho = \rho_n \cdot H/H_{c2}$ would amount to only about 0.1 Ω cm at this field and naturally could not exceed the normal-state value $\rho_n \approx 0.7$ Ω cm even at $H_{c2}$. The measured resistance surpasses this bound tenfold.

The low-temperature dissipation is indeed excess resistance above the normal state, and not a reflection of a putative low-temperature insulating normal-state behavior otherwise hidden by superconductivity. This would be a distinct possibility given that the normal state of underdoped cuprates often shows an insulating behavior at low temperatures once superconductivity is suppressed (*19, 20*). Yet fully suppressing the superconductivity in near-optimally doped Tl2201 is beyond the reach of laboratory magnets given the extreme values of the upper critical field already in the most favorable direction for fields along $c$ (*21*).

To nonetheless demonstrate the resistance enhancement, we turn to more overdoped samples, in which $T_c$, and with it $H_{c2}$, is lower. At $T_c$ = 67 K, the aligned resistance already rises above that of the field-suppressed state between about 30 and 45 K and climbs to twenty times the normal-state resistivity at $T_c$ (Fig. 2A). At $T_c$ = 28 K, a field of 18 T along $c$ destroys superconductivity entirely, providing the normal-state resistivity at the same field and temperature as the aligned measurement, and the aligned resistance exceeds it by a factor of three (Fig. 2B). The normal-state magnetoresistance above $T_c$ amounts to at most $\frac{\Delta\rho(18\ \mathrm{T})}{\rho(0)} \approx 30\%$ in either field orientation, far too small to account for this difference. The superconducting state is therefore substantially more resistive than the normal state, $\rho > \rho_n$, which is the key experimental observation of this work.

Weakening the superconducting order parameter, by temperature or current, unusually reduces the resistance instead of increasing it. This is equally reflected in the doping dependence. The dissipation is largest near optimal doping, reaching 6.8 Ω cm in the $T_c$ = 85 K device, and decreases further into the overdoped regime, to 5.4 Ω cm at $T_c$ = 67 K and 0.21 Ω cm at $T_c$ = 28 K. Adding carriers in the overdoped regime weakens the superconducting gap, which is found to suppress the dissipation in the superconducting state. Counterintuitively, the stronger the superconducting order, the larger the absolute excess resistance above the normal state.

The excess resistance is linked to the dynamics of Josephson vortices in such strongly layered superconductors. When the coherence length perpendicular to the planes, $\xi_c$, is shorter than the interlayer spacing $s$, the crystal acts as a natural stack of intrinsic Josephson junctions (*8, 22*). A magnetic field applied precisely parallel to the planes enters as Josephson vortices, each carrying one flux quantum $\Phi_0$ (*23*). Their structure differs fundamentally from that of an Abrikosov vortex (Fig. 3A), in whose center the superconducting order collapses within a coherence length, leaving unpaired single-electron states in the core. A Josephson vortex (*24*), by contrast, leaves the order parameter largely intact, as the superfluid density is already suppressed naturally between the $CuO_2$ planes, and therefore has no defined normal core. Instead, its phase winds smoothly over the Josephson length $\lambda_J$ (Fig. 3B) (*23, 25*), which makes it a soliton of the coupled sine-Gordon equations that govern the stack rather than a vortex in the conventional sense.

The dissipation associated with their motion is correspondingly distinct. A moving vortex generates a time-varying electric field, which dissipates energy by accelerating single particles. For an Abrikosov vortex, these are the quasiparticles of its normal core, which tie the Bardeen–Stephen resistance to the normal-state resistivity (*1*). The motion of core-less Josephson vortices is damped only by residual quasiparticles in their surroundings, whose density below $T_c$ is gapped out except near the nodes of the d-wave order parameter (*10*). Their viscosity is set by the quasiparticle conductivity, which is mainly given by the density of unpaired electrons (*26, 27*). Their mobility, the velocity per unit driving force, thus exceeds that of a core-bearing vortex in the same material by nearly two orders of magnitude. This exposes an important duality between vortices and charge (*28*). A superconductor can only be a perfect charge conductor when it is an insulator for vortices, for example by pinning. The term Josephson solitonic insulator describes a *charge* insulator, distinguishing it from a vortex insulator, a state of localized vortices.

The physics of the Josephson solitonic insulator is based on the conceptual foundations laid by Clem, Bulaevskii, and Koshelev, who modeled their electrodynamics (*23, 26, 27*). Building on this, flux-flow measurements were used to extract the quasiparticle resistivities of BSCCO (*10*). This cuprate was chosen for its ease of fabrication and for the well-defined junctions that result from its high anisotropy (*29*). These pioneering works established the physical principles and mechanisms for the predicted excess resistance. However, the interlayer resistivity of BSCCO already shows pronounced insulator-like behavior in the normal state (*9*), precluding the observation of a vortex-driven enhancement against this insulating background (*10*).

The observation we report here rests on three key materials properties of Tl2201. First and most important, the *c*-direction transport of Tl2201 is metallic, unlike most intrinsic Josephson junction systems (*8*), so that the normal state provides a falling baseline against which an insulating state emerges unambiguously. Second, it is highly anisotropic such that it exhibits Josephson interlayer coupling. This is confirmed by scanning SQUID images of interlayer Josephson vortices, which give an interlayer penetration depth of $\lambda_{\mathrm{c}} \approx 19$ μm (*30, 31*). Together with the in-plane penetration depth $\lambda_{\mathrm{ab}} \approx 168$ nm (*32*), this yields an anisotropy $\gamma = \lambda_{\mathrm{c}}/\lambda_{\mathrm{ab}} \approx 110$, with some variation between samples and methods (fig. S5). This gives $\lambda_J = \gamma s \approx 130$ nm, where $s$ denotes the interlayer distance. While both high anisotropy and metallic interlayer transport are common among cuprates, finding both in the same material is rare. Fully oxygenated $YBa_2Cu_3O_7$ shows no intrinsic Josephson effects; these appear only once oxygen is removed and the interlayer transport turns non-metallic (*8, 33*). Overdoped $La_{2-x}Sr_xCuO_4$, in turn, loses its Josephson character as it becomes a three-dimensional metal (*34*). Tl2201, by contrast, combines both features, even far into the overdoped regime (Fig. 2B).

Lastly, the vortices remain far from the relativistic limit. A vortex lattice moving at velocity $v$ generates a voltage $V = vBs$ across each junction, which in the linear, low-current part of the current–voltage characteristic remains at tens of microvolts in our samples (Fig. 1E, table S1). The corresponding velocities in this regime do not exceed 1.9 km/s at 18 T, at least two orders of magnitude slower than the renormalized speed of light within the stack, the so-called Swihart velocity $c_s = c \cdot s / (2\lambda_{ab}\sqrt{\varepsilon}) = 300$ km/s, where $c$ is the speed of light in vacuum, $\lambda_{ab} \approx 168$ nm the in-plane penetration depth (*32*) and $\varepsilon \approx 12$ the low-frequency dielectric constant along *c* (*35*). The response is therefore linear and viscous, and the high resistance reflects a low viscosity, not a high velocity. By contrast, in more insulating systems like BSCCO, flux-flow experiments can reach the relativistic limit (*10*). As vortices approach the Swihart velocity, the drag on them rises steeply and relativistic corrections such as Cherenkov radiation (*36*) enforce the speed-of-light barrier.

Dissipation in the Josephson solitonic insulator is governed by the quasiparticle conductivity $\sigma$, which is distinct from the conductivity of the normal state. As in a two-fluid model, $\sigma$ relates the induced electric fields to quasiparticle currents, $j_{qp} = \sigma E$, in the presence of a superconducting condensate. It encodes both the density of unpaired quasiparticles, which strongly decreases upon cooling as they enter the condensate, and their lifetime, which grows. Within the planes the two effects largely compensate, whereas interlayer hopping vanishes for the remaining nodal quasiparticles (*4*). The single-particle gap of the superconducting state thus gives the interlayer quasiparticle transport its semiconducting, or insulating, nature. In dc transport this gap is masked by the parallel conductance of the superfluid, but it appears in single-particle response functions like microwave or thermal conductivity. One valid interpretation of the Josephson solitonic insulator is that the Josephson physics couples the dc conductance channel to that at microwave frequencies.

The electrodynamics of this have been worked out and allow direct extraction of the quasiparticle conductivities. Our measurements probe the dense limit, in which Josephson vortices fill every junction and neighboring vortices start to overlap. This happens above the geometric crossover field $B_{cr} = \Phi_0/(\pi\gamma s^2) \approx 4.4$ T, which covers most of our field range. There, the resistivity of an infinite stack without pinning follows (*27*):

$$\rho_{ff}(B) = \frac{1}{\sigma_c} \frac{B^2}{B^2 + B_\sigma^2}, \quad B_\sigma = \sqrt{\frac{\sigma_{ab}}{\sigma_c}} \frac{\Phi_0}{\sqrt{2}\pi\gamma^2 s^2}, \qquad (1)$$

where $\sigma_c$ and $\sigma_{ab}$ are the interlayer and in-plane quasiparticle conductivities. At high fields the resistivity is expected to saturate at the interlayer quasiparticle resistivity $1/\sigma_c$, which takes the place of $\rho_n$ in Bardeen–Stephen flux flow, while the in-plane quasiparticles set the field scale $B_\sigma$. In the dense limit, the resistivity in Fig. 2C follows this form with $B_\sigma \approx 18$ T at 2 K, so that, within the uncertainty of the fit, at 18 T it has reached about half of its predicted saturation value (fig. S5). Further experiments under higher fields are called for to test this postulated saturation. As the temperature is lowered, $\sigma_{ab}$ remains essentially unchanged, whereas $\sigma_c$ drops to about 0.07 $(\Omega \text{ cm})^{-1}$ at 2 K (Fig. 2D). This unveils a strong enhancement of the conductivity anisotropy, which grows up to $\frac{\sigma_{ab}}{\sigma_c} \approx 4 \times 10^5$ at 2 K.

Supercurrents relax by unwinding the phase of the order parameter, and under these circumstances the Josephson vortices, far more mobile than core-bearing vortices, unwind the phase more efficiently than quasiparticle scattering can relax normal-state currents. The same mechanism explains the inverse response, as any perturbation that weakens superconductivity, such as a higher temperature or stronger overdoping, creates more unpaired quasiparticles, which damp the vortex motion and lower the resistance (*23*, *26*, *27*). The freezing out of thermally excited quasiparticles upon cooling accounts for the insulating temperature dependence, while the nodal quasiparticles retained by the d-wave state in the presence of disorder keep the damping finite, so the resistance saturates in the low-temperature limit.

This simple picture of highly mobile Josephson vortices at the origin of this insulating state implies a state that remains phase coherent within the planes while it dissipates, which remarkably is observed experimentally. When the field is both aligned within the plane and parallel to the sidewall, a pronounced periodic modulation of the interlayer resistivity appears (Fig. 3D). The period 0.169 T matches the magnetic field that adds one flux quantum per double layer across the device width $w$ = 5.43 μm, $\delta B \cdot 2s \cdot w = 1.03\ \Phi_0$, expected for a highly anisotropic triangular lattice in which vortices in adjacent junctions are displaced by half a period (Fig. 3C). This quantitatively matches the flux-flow oscillations reported in BSCCO (*11*) and in other layered superconductors (*12*, *37*), which typically occur in the range of a few tesla, beyond which vortex jamming can restore zero resistance (*11*).

The oscillations arise because, even though bulk pinning of Josephson vortices is highly inefficient, the barrier for vortex entry and exit impedes their flow and induces a small but non-zero critical current that oscillates with commensurability in a finite sample (fig. S4) (*38*, *39*). At 12 T, neighboring vortices within a junction are only $a = \Phi_0/(Bs) \approx 150$ nm apart, about 40 across the width and some $3 \times 10^5$ in the whole device. Driven by a small current, this lattice crosses the device width in 11 ns (Fig. 3D). Despite this rapid motion, with billions of vortices crossing each junction every second, they form a fully developed dynamical lattice, and the resistance is exceptionally sensitive to commensurability. Notably, the oscillatory amplitude alone exceeds three times the room-temperature resistance. The limits of the excess resistance and oscillations were further probed in pulsed fields. While the inherent vibrations of this technique cause challenges with the narrow field acceptance angle of the Josephson solitonic insulator, the commensurability oscillations were observed at least up to 30 T (fig. S6), and likely persist even higher if field alignment could be better controlled. A period of one flux quantum per two junctions requires every junction to be filled, as expected for the dense vortex lattice, in which the resistance is expected to approach saturation at higher magnetic fields (fig. S5).

The Josephson solitonic insulator occupies a conceptually distinct region in the landscape of resistive superconducting states (Fig. 4). Supercurrents flow without loss if the order parameter $\Psi(r) = \Psi_0(r)e^{i\theta(r)}$ is rigid, meaning that its phase $\theta$ can be twisted without rupturing the superconductor itself. Dissipative superconducting states can be grouped into two classes. In the first, Cooper pairs form but are prevented from condensing into a globally phase-coherent state. Typical examples are amorphous, granular or disordered systems, where pairing is local but frustration or Coulomb blockade suppresses coherent pair transport (*40*, *41*). Close to superconductor–insulator transitions, localized pairs can even produce large resistances, as in Cooper-pair insulators (*42*, *43*), sometimes termed superinsulators (*44*). The Josephson solitonic insulator occurs within an ordered crystal and belongs to the second class. Here, the phase is globally coherent, yet mobile vortices provide a highly effective channel to unwind phase gradients, that is, to relax a supercurrent in a dissipative process. The same mechanism underlies the resistance in Bardeen–Stephen flux flow (*1*) or in Berezinskii–Kosterlitz–Thouless (BKT) systems (*45*, *46*), and, via phase slips, in low-dimensional superconductors (*47*, *48*).

As such, the Josephson solitonic insulator is unique as a highly dissipative state that occurs in a phase-coherent system, and, unlike incoherent systems, it can readily be changed back into a robust zero-resistance conductor by modulating the vortex mobility. This is directly seen when the field is tilted by a fraction of a degree. The angled field forces flux lines to penetrate the $CuO_2$ planes as pancake vortices (*22*, *25*), whose normal cores pin and restore zero resistance. Equally striking is the role of the current direction. The same Josephson vortex lattice that slides freely under an interlayer current is immobile for in-plane currents. These would drive the flux lattice across the superconducting planes, which the vortices can only cross by forming Abrikosov-like cores. The system thus remains a zero-resistance conductor for in-plane currents, but acts as an insulator for interlayer currents. This highlights an interesting extension of the charge–vortex duality, as the extreme anisotropy of vortex mobility in layered superconductors imprints the opposite anisotropy into the charge conductivity. In contrast, superconductor–insulator transitions are usually found in isotropic systems, reached by tuning disorder, thickness or magnetic field across a critical point (*49–51*). Here, superconductor and insulator are two directional responses within a single system.

These observations raise further questions about the ultimate limits of dissipation. In the dense limit the dissipation is bounded by the interlayer quasiparticle conductivity, prompting searches for superconductors in which this ceiling lies higher still. The intimate proximity between zero and high resistance states may also lead to interesting non-linear switching applications, akin to transistor operation at lowest temperatures. Extending the zero-resistance state of superconductors towards higher temperatures, fields and currents is an intellectual challenge pursued jointly by physics, chemistry and materials science, and a program of evident practical importance. Expanding the horizon of dissipative superconducting states is a connected challenge in its own right. Superconductors are naturally drawn towards coherence as their Cooper pairs synchronize into a single macroscopic state, and this collective order generically endows the condensate with phase stiffness, so that without fine-tuning or special care the zero-resistance state is difficult to avoid. Precisely this robustness becomes the main obstacle in the search for dissipative states that do not destroy superconductivity altogether. Highly unusual conditions must be engineered to push superconductivity to its limits, whether spatial textures of disorder, granularity, or, as here, well-controlled crystalline anisotropy. It is here that our understanding of superconductivity is tested and sharpened and, counterintuitively, dissipative superconducting states may hold the key to expanding the space of dissipationless superconductivity.

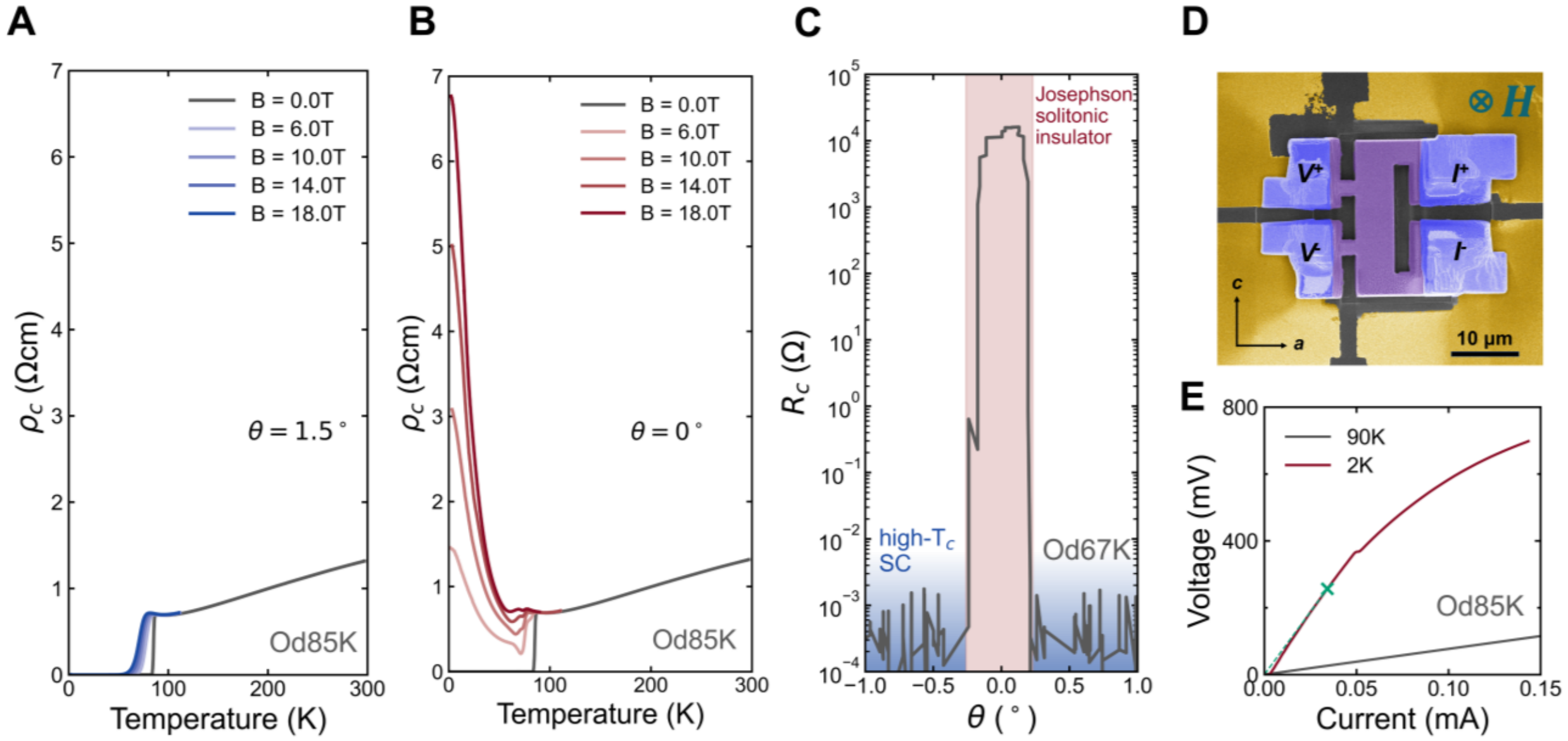

**Fig. 1. An inverted resistive transition in the interlayer transport of Tl2201**. (**A**) Interlayer resistivity of a device with $T_c$ = 85 K with field tilted by θ = 1.5° from the $CuO_2$ planes. (**B**) As (A), with the field aligned with the planes (θ = 0°), taking the maximum of $V/I$ at each temperature (see E). This depicts the Josephson solitonic insulator. (**C**) Interlayer resistance of a device with $T_c$ = 67 K as the field is rotated through the plane at B = 16 T and T = 10 K. Within ±0.2° (shaded) the resistance rises by at least seven orders of magnitude above the noise floor. (**D**) False-colored scanning electron micrograph of a cryogenically fabricated *c*-axis device on a gold-coated sapphire substrate (yellow), with contacts (blue) and the measured bar (purple). The field points into the image. (**E**) Current–voltage characteristics of the device with $T_c$ = 85 K in the normal state (90 K) and at 2 K in an aligned field of 18 T. Dashed: line from the origin to the maximum of $V/I$ (cross).

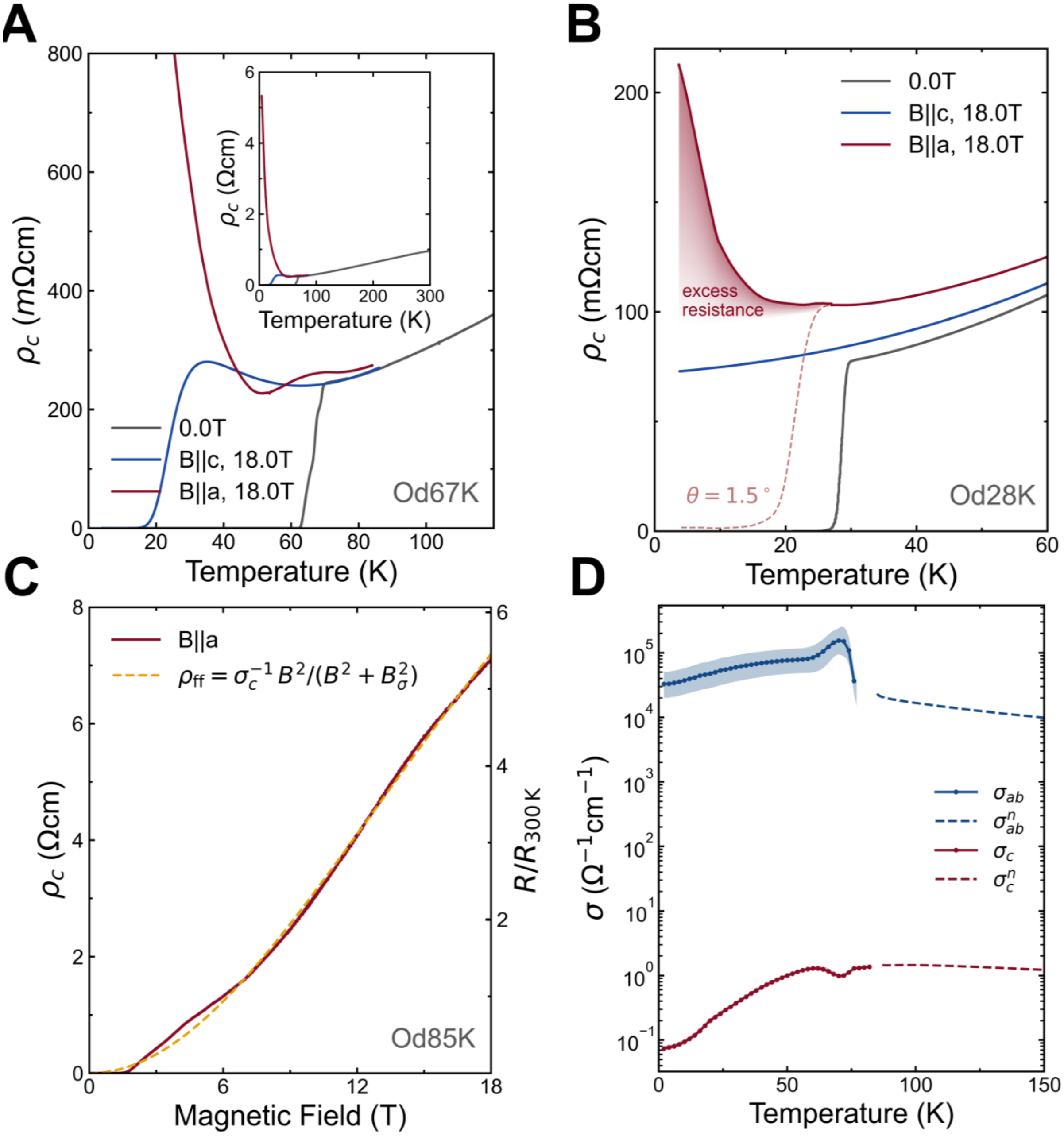

**Fig. 2. Dissipation beyond the normal state.** (**A**) Device with $T_c$ = 67 K at 18 T applied field along *c* (blue) and in the plane (red), with zero-field data (gray). Inset: full temperature range. (**B**) Device with $T_c$ = 28 K, in which 18 T along *c* suppresses superconductivity entirely and provides the normal state at the same field and temperature. Shaded: excess resistance. Dashed: field tilted by 1.5° from the planes. This device was measured in a three-terminal configuration. A constant contact contribution of 15 Ω has been subtracted from all curves, and the remaining 2% offset of the tilted curve reflects its weak dependence on temperature and field. (**C**) Interlayer resistivity of the device with $T_c$ = 85 K versus in-plane field at 2 K, with an excitation amplitude of 175 µA. Dashed: fit of Eq. 1 (fig. S5). Below 1.4 T the current lies below the depinning current (fig. S4). (**D**) Interlayer

and in-plane quasiparticle conductivities, $\sigma_c$ and $\sigma_{ab}$, of the same device, obtained from fits of Eq. 1 at each temperature with $\gamma \approx 110$. Shaded: combined uncertainty from the anisotropy $\gamma \approx 100–125$, set by the interlayer penetration depth $\lambda_c = 19 \pm 2$ μm (*30*, *31*), and from the fits (one standard deviation). Dashed: normal-state conductivities, interlayer from this device and in-plane from a microstructure with matching $T_c$ (*7*). Data in aligned in-plane fields are taken as the maximum of $V/I$. All other curves are from the $1\omega$ lock-in signal.

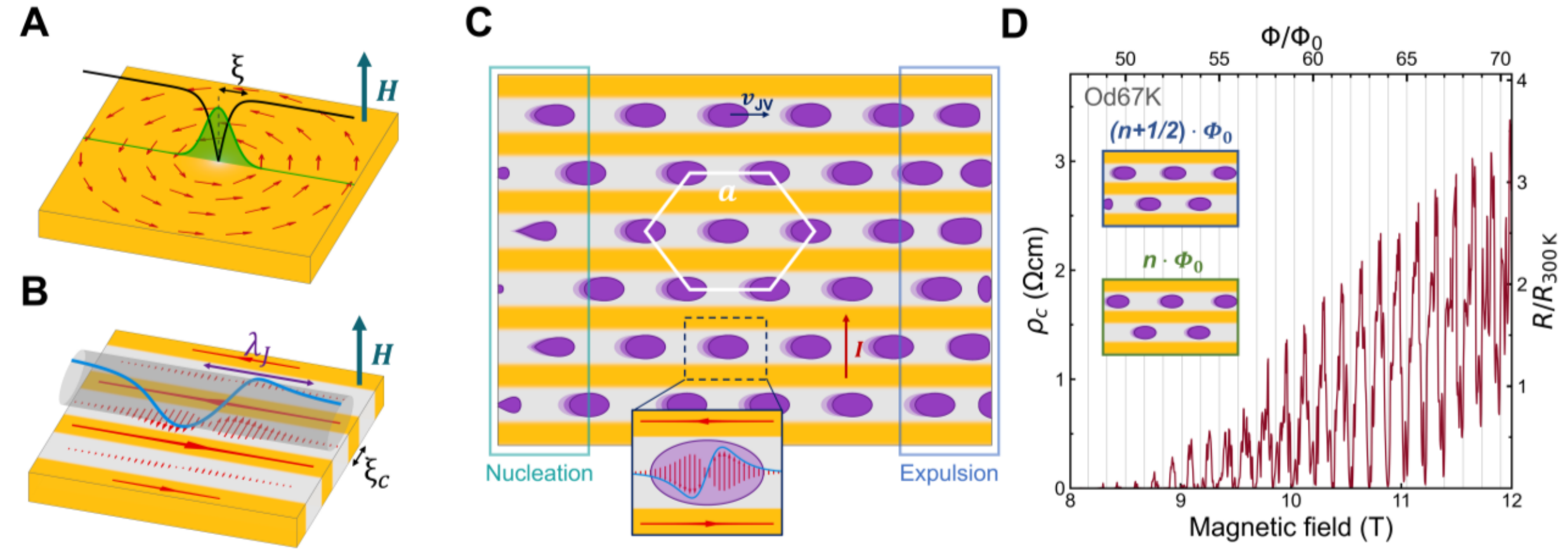

**Fig. 3. A coherent lattice of core-less Josephson vortices.** (**A**) Abrikosov vortex: supercurrents (red) circulate around a core in which the order parameter (black) is suppressed over the coherence length $\xi$, leaving quasiparticle core states (green) whose scattering ties Bardeen–Stephen dissipation to the normal-state resistivity. (**B**) Josephson vortex in a field parallel to the planes. The gauge-invariant phase difference (blue) winds by $2\pi$ over the Josephson length $\lambda_J$, carried by in-plane and interlayer supercurrents (red), without a core. (**C**) Moving vortex lattice (not to scale; vortices are drawn separated for clarity, whereas at high fields neighboring vortices overlap). The interlayer current $I$ drives the vortices along the layers with velocity $v_{JV}$, from nucleation at one edge to expulsion at the other. Vortices in adjacent junctions are displaced by half their spacing $a = \Phi_0/(Bs)$, forming an anisotropic triangular lattice (white hexagon); at 12 T, $a \approx 150$ nm, more than a hundred times the interlayer spacing $s$. Inset: a single vortex, as in (B). (**D**) Interlayer resistivity of the device with $T_c = 67$ K versus in-plane field at 2 K and 3.4 $\mu$A. Top axis: flux per double layer: $\Phi = 2swB$, with the effective width w = 5.27 μm. The lattice fits the width at integer flux ($n \cdot \Phi_0$, minima) and not at half-integer flux ($(n+½) \cdot \Phi_0$, maxima), as sketched in the insets.

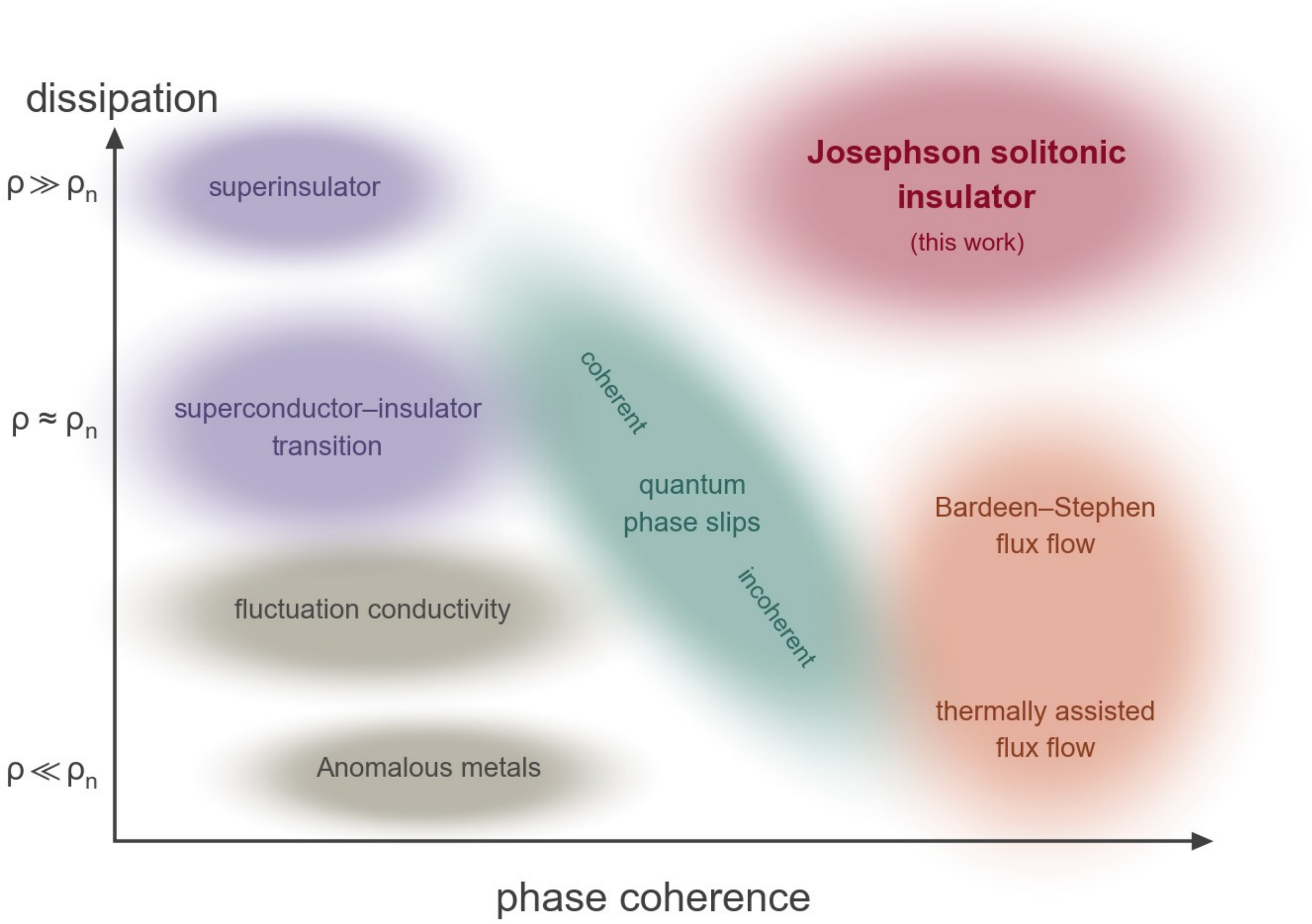

**Fig. 4. The Josephson solitonic insulator within the landscape of dissipative superconducting states.** Schematic map of dissipative states in superconductors, organized by the degree of global phase coherence (horizontal) and by the dissipation relative to the normal state of the same material (vertical). Regions are qualitatively placed based on reports by refs. (*1*, *40–44*, *47–54*).

**Acknowledgments:** We thank A. E. Koshelev, M. Fechner, R.D.H. Hinlopen, C.M. Guo, D. Gitaric and B. Torrigino for the helpful discussions. Claude (Anthropic; Opus 5.5) was used to assist with language editing and numerical consistency checks; all content was checked by the authors, who take full responsibility for it. A portion of this work was performed at the LNCMI-CNRS, a member of the European Magnetic Field Laboratory (EMFL). We acknowledge the Technology Platform CHyN Clean Room Bahrenfeld, operated by the University of Hamburg, DESY and the MPSD, for access to its facilities. X-ray absorption measurements were performed at beamline BL14U of NanoTerasu.

**Funding:**

Deutsche Forschungsgemeinschaft (DFG, German Research Foundation), project ID 501654252, “PILLAR: Dynamics in mesoscopic pillars of quasi-two-dimensional electron systems” (L.H.)

European Research Council (ERC) under the European Union’s Horizon Europe research and innovation programme, Consolidator Grant XBEND, grant agreement No. 101080740 (P.J.W.M., F.V.)

Deutsche Forschungsgemeinschaft (DFG) through the Würzburg-Dresden Cluster of Excellence on Complexity and Topology in Quantum Matter, ctd.qmat (EXC 2147, project ID 390858490) (A.P.M., A.M., S.K.)

Max Planck Society through the Max Planck Graduate Center for Quantum Materials, MPGC-QM (A.M., L.H.)

International Max Planck Research School for Chemistry and Physics of Quantum Materials, IMPRS-CPQM (A.M.)

International Max Planck Research School for Ultrafast Imaging and Structural Dynamics, IMPRS-UFAST (L.H., D.H., F.V.)

Engineering and Physical Sciences Research Council (EPSRC), grant EP/P024564/1 (A.W.R.)

EU COST Action CA21144 (SUPERQUMAP) (V.B.G.)

**Author contributions:** C.Pu., P.J.W.M. and A.P.M. conceived the project. S.K. grew the single crystals. L.H., A.M. and C.Pu. fabricated the microstructures with the help of D.H. and M.B. L.H. and A.M. designed and performed the transport experiments with help from C.Pu., F.V. and D.H. L.H. and S.B. performed the pulsed-field measurements with support from C.M.D., D.V. and C.Pr. T.Ni., T.Na. and S.O. performed and analyzed the synchrotron X-ray absorption measurements. L.H., C.Pu., A.W.R., V.B.G. and P.J.W.M. interpreted the data. L.H. and P.J.W.M. wrote the manuscript with contributions from all authors.

**Competing interests:** Authors declare that they have no competing interests.

**Data, code, and materials availability**: All data and code used in the analysis will be deposited in a public repository with a DOI upon publication.

## Supplementary Materials

Materials and Methods<br>
Supplementary Text<br>
Figs. S1 to S6<br>
Table S1<br>
References (*55–58*)

# Materials and Methods

**Crystal growth.** Single crystals of $Tl_2Ba_2CuO_{6+\delta}$ were grown by a self-flux method (*55*). Before microstructuring, the crystals were annealed in oxygen to increase the interstitial oxygen content, mounted on SEM stubs and oriented by single-crystal X-ray diffraction (Rigaku XtaLAB Synergy-DW).

**Cryogenic microstructuring.** The *c*-axis devices were fabricated following the protocol of ref. (*7*). Lamellae were cut in a ThermoFisher Helios 5 PFIB UXe Xe-plasma focused ion beam equipped with an Aquilos cryostage. All milling and polishing steps were performed at −190 °C to suppress beam-induced heating and the associated loss of interstitial oxygen. Lamellae of typically $30 \times 100$ $\mu m^2$ and 10 µm thickness were cut along the *c* axis at 30 kV and 60 nA and transferred in situ onto a TEM grid. They were thinned to about 5 µm at 30 kV and 4 nA, with the stage tilt adjusted to keep the surfaces parallel to the crystallographic planes. Contact edges sloped at 45° were milled through the full lamella thickness, followed by a final low-energy polish at 2 kV and 10 nA from several orientations. Low-ohmic contacts were achieved by removing surface contaminants with Ar-ion etching in a Kaufman ion source (0.2 nm/min for 30 min), followed by in situ Au sputtering at 1 kW for 30 s. This procedure consistently produced ohmic contacts of 1–10 Ω. Back in the FIB, a protective Pt layer was deposited onto the metallized contact edges (16 kV, 0.43 nA). The lamellae were then transferred onto Au-coated sapphire substrates, where FIB-induced Pt deposition (30 kV, 4 nA and 1 nA) provided both mechanical support and electrical contact. In the final step, lamella and substrate were patterned at −190 °C (30 kV, 1 nA) to define the four-terminal *c*-axis geometry and to separate the contact pads in the Au film (Fig. 1D). All device dimensions were measured by scanning electron microscopy and are listed in table S1, where the number of junctions is the device length along *c* divided by the interlayer spacing $s$ = 11.6 Å.

**Doping control.** After fabrication, the hole doping of each device was set by annealing at 250 °C, either in oxygen (1 bar) to increase the oxygen content or in vacuum to reduce it and raise $T_c$, followed by a rapid quench (*7*). The anneals were stopped before equilibrium was reached, since sapphire-mounted devices deform above 300 °C. The resulting transition temperatures are given in table S1.

**Resistivity measurements.** Temperature and field sweeps between 2 and 300 K were performed in an Oxford Instruments liquid-helium cryostat with an 18 T superconducting magnet and a mechanical single-axis rotator. The detailed angle sweeps of Fig. 1C were recorded in a second Oxford Instruments cryostat with a 16 T magnet. Because the resistive state exists only within a fraction of a degree of the planes, the field was aligned about 10 K below $T_c$, where the resistance peak is broader, by iteratively maximizing the resistance as a function of angle. Because the resistance depends so sharply on angle, small drifts of the alignment over long measurements change the absolute values by several percent between runs, as between the temperature sweeps of Fig. 1B (6.8 Ω cm at 2 K and 18 T) and the field sweep of Fig. 2C (7.2 Ω cm). Four-point resistance measurements were performed with a SynkTek MCL1-540 multichannel lock-in amplifier, using alternating currents of 2 to 350 µA at frequencies between 13 and 77 Hz. The device with $T_c$ = 28 K was instead measured in a three-terminal configuration, with a constant contact contribution of 15 Ω subtracted. The current was set by sourcing a voltage through a series resistor of 25 to 100 kΩ. Unless stated otherwise, the resistance was determined from the first-harmonic ($1\omega$) lock-in signal. Current–voltage characteristics were reconstructed from the time-domain waveforms recorded simultaneously by the lock-in amplifier. In the Josephson solitonic insulator, where these characteristics are non-linear, the resistance was instead taken as the maximum of $V/I$ along each characteristic, up to the excitation amplitude (Fig. 1B; in-plane data of Fig. 2; fig. S5, A to C). Where $V/I$ increases up to the largest applied current, as near $T_c$, the value at that current was used. At the maximum of V/I the dissipated power remains below 10 µW (255 mV at 34 µA for the device with $T_c$ = 85 K at 2 K and 18 T), and it reaches about 100 µW at the largest currents applied. As the resistance of this state falls with increasing temperature, any self-heating lowers the measured values, which are therefore lower bounds. Figure S3 shows representative characteristics and compares this procedure with fixed currents.

**Pulsed-field measurements.** Measurements in pulsed magnetic fields up to 65 T were performed at the Laboratoire National des Champs Magnétiques Intenses in Toulouse. The interlayer resistance was measured with a numerical lock-in technique: the voltage across the device and the excitation current of 5 µA were digitized at 500 kHz with a National Instruments PXI-5922 and demodulated in software. The current was set by sourcing a voltage through series resistors of 0.95 to 2.1 MΩ. The upper critical fields (fig. S2) were measured at an excitation frequency of 5.43 kHz, the commensurability oscillations (fig. S6) at 22.51 kHz.

**X-ray absorption mapping.** The oxygen distribution was mapped by scanning transmission X-ray microscopy (STXM) in total electron yield (TEY) mode at beamline BL14U of NanoTerasu. Images were recorded at photon energies of 523 eV, below the oxygen K edge, and 533 eV, near the edge, with a pixel size of 0.1 µm. After spatial registration, the 533 eV image was divided pixel by pixel by the 523 eV image to obtain an oxygen K-edge intensity ratio map.

**Table S1**. Device dimensions and number of junctions.

| Device | length | width | thickness | # Junctions |
| --- | --- | --- | --- | --- |
| Od85K, $T_c$ = 85 K | 7.55 µm | 9.98 µm | 6.9 µm | 6500 |
| Od67K, $T_c$ = 67 K | 8.63 µm | 5.43 µm | 2.93 µm | 7400 |
| Od28K, $T_c$ = 28 K | 7.86 µm | 2.87 µm | 2.81 µm | 6800 |

# Supplementary Text

## I. Tests for oxygen homogeneity

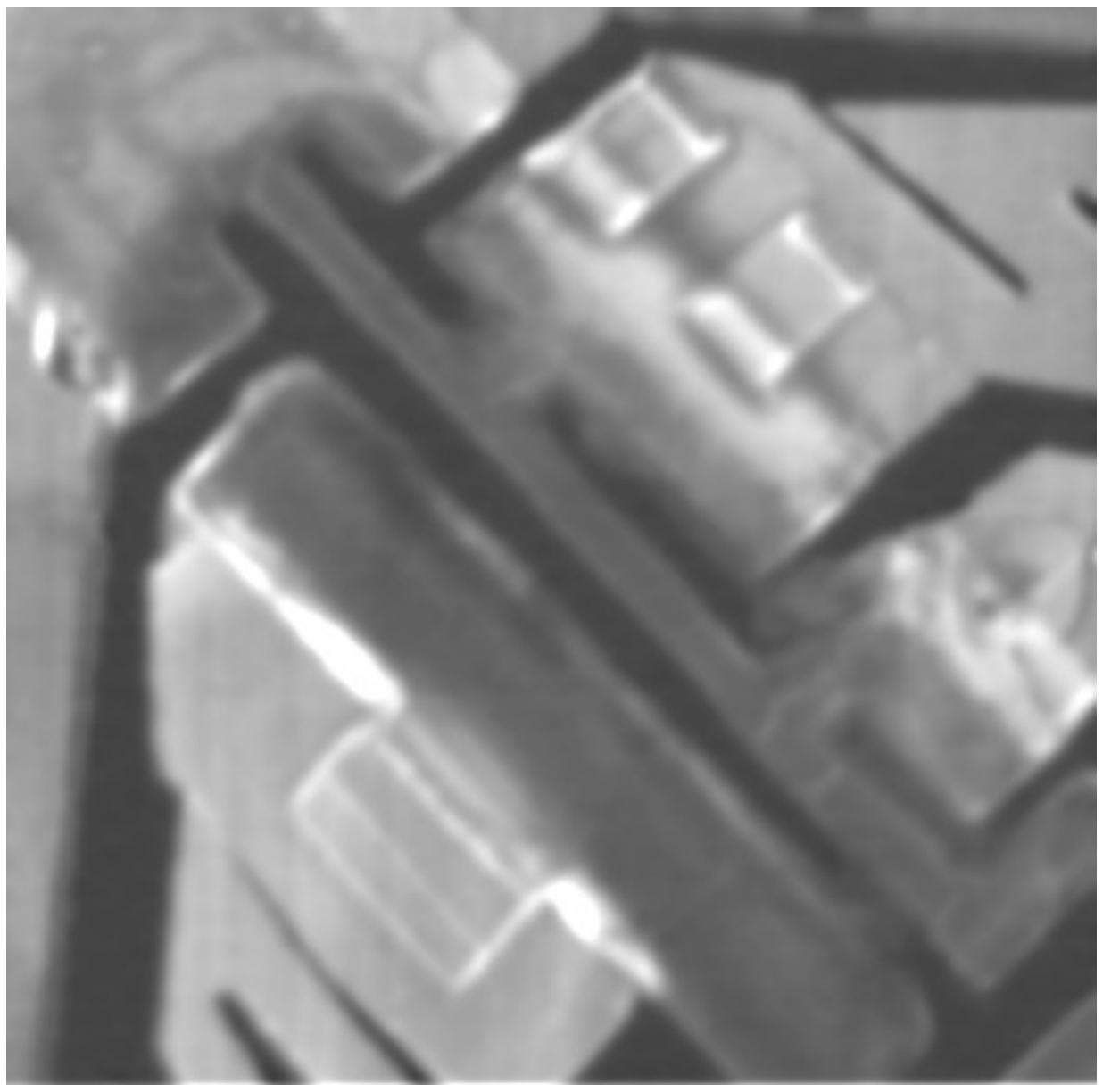

**Fig. S1. Oxygen homogeneity of a cryogenically fabricated device.** Oxygen K-edge intensity ratio map, $I(533 \text{ eV})/I(523 \text{ eV})$, of a $Tl_2Ba_2CuO_{6+\delta}$ device fabricated with the same cryogenic process as the devices of this work but mounted strain-free on a SiN membrane, recorded by scanning transmission X-ray microscopy in total electron yield mode.

To test whether the cryogenic microstructuring preserves the oxygen distribution, we mapped the oxygen K-edge absorption of a device fabricated in the same way as those of this work (Materials and Methods). Dividing the near-edge by the pre-edge image removes topographic and detection contrast common to both. The resulting ratio is broadly uniform across the device, with no systematic variation between the bar, the contact regions and the milled edges. As total electron yield probes only the topmost few nanometers, the map is sensitive precisely to the surface layers most exposed to the ion beam.

## II. Upper critical fields and high-field behavior

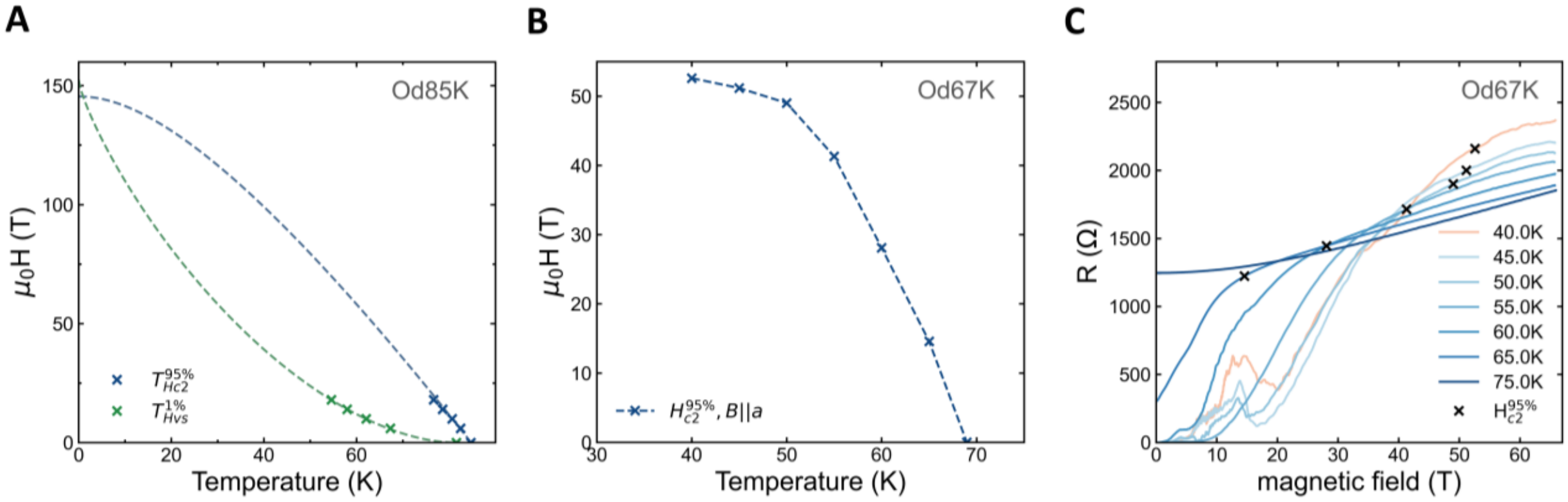

**Fig. S2. In-plane upper critical field.** (**A**) Device with $T_c$ = 85 K, from temperature sweeps at fixed field up to 18 T, with the in-plane field tilted by 1.5° from the planes. Blue crosses mark where the interlayer resistance reaches 95% of its normal-state value ($H_{c2}$), green crosses where it reaches 1% (vortex-solid melting field $H_{vs}$). Dashed lines show a WHH fit (*15*) to $H_{c2}$ and a fit to $H_{vs}$ following (*21*), both extrapolated to $T = 0$ K. (**B**) $H_{c2}$ of the device with $T_c$ = 67 K for B∥a, from the pulsed-field sweeps in (C). $H_{c2}$ is defined as the field at which the resistance reaches 95% of a linear fit to the high-field magnetoresistance, extrapolated to lower fields. The dashed line is a guide to the eye. (**C**) Interlayer resistance of the same device versus field up to 65 T between 40 and 75 K. Crosses mark $H_{c2}$ as plotted in (B).

For the device with $T_c$ = 85 K, a Werthamer–Helfand–Hohenberg (WHH) fit to the in-plane data extrapolates to $H_{c2}(0) = 146 \pm 17$ T. An independent estimate from the vortex-solid melting field gives $H_{vs}(0) = 152 \pm 8$ T. We take these extrapolations only as order-of-magnitude estimates, which show that our dc fields lie far below the critical field.

Pulsed-field measurements on the device with $T_c$ = 67 K (B, C) give the same scale. Close to $T_c$, $H_{c2}$ rises at about 3 T/K, which in the WHH form, $H_{c2}(0) \approx 0.69\ T_c\ |dH_{c2}/dT|$, corresponds to roughly 140 T. Below 50 K, the estimated $H_{c2}$ bends down, as Josephson-vortex flow sets in and the available fields no longer define a clear linear part of the magnetoresistance.

# III. Non-linear behavior and resistance determination

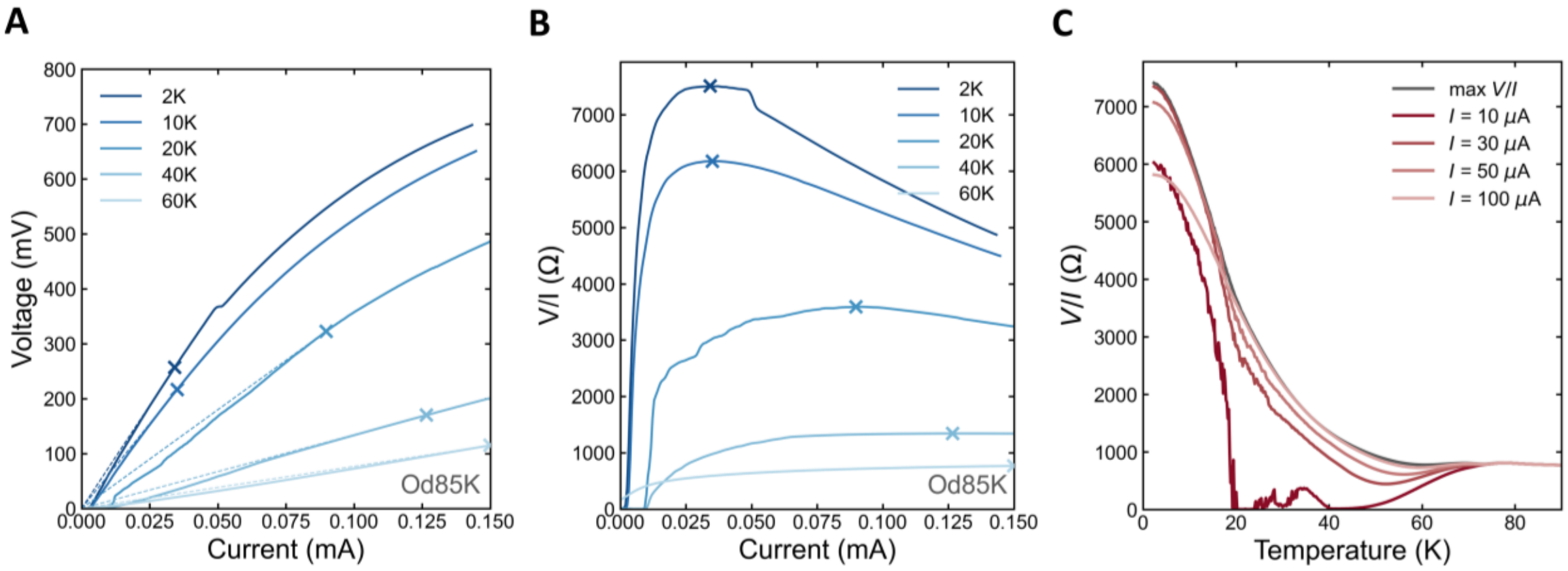

**Fig. S3. Determination of the resistance in the Josephson solitonic insulator.** Device with $T_c$ = 85 K in an aligned in-plane field of 18 T. (**A**) Current–voltage characteristics at selected temperatures. Dashed lines connect the origin to the maximum of $V/I$ (crosses). (**B**) $V/I$ versus current at the same temperatures. (**C**) $V/I$ versus temperature at fixed currents, and the maximum of $V/I$ (gray) as used in Fig. 1B.

In the linear flux-flow branch above the critical current $I_c$, the voltage follows $V \approx R_{ff} (I - I_c)$, where the flux-flow resistance $R_{ff} = \mathrm{d}V/\mathrm{d}I$ is the quantity usually reported (*18*). The ratio $V/I = R_{ff} (1 - I_c/I)$ is therefore always smaller than $R_{ff}$ and approaches it only at currents much larger than $I_c$. At such currents, however, the characteristic already bends downward, which lowers $V/I$ further. The maximum of $V/I$ thus always lies below the flux-flow resistance and is a conservative estimate of it.

The maximum of $V/I$ is broad: at 2 K, $V/I$ stays within a few percent of it between about 25 and 50 μA (B), so its value hardly depends on where along the characteristic it is taken. Near $T_c$, $V/I$ instead increases with current (60 K), as in a conventional superconductor; the downward bending develops only on cooling.

Any single fixed current misrepresents part of the temperature range (C). At 10 μA, the current lies below the critical current between about 20 and 45 K, and the resistance largely vanishes. At 100 μA, the curve follows the maximum above about 20 K but lies about 20% below it at 2 K. Nevertheless, every fixed current from 30 μA upward shows the rise on cooling, by nearly an order of magnitude below 50 K, and the maximum of $V/I$ forms the envelope of these curves.

The jump at about 50 μA in the 2 K characteristic (A) lies above the maximum of $V/I$, at vortex velocities near 3 km/s. It is consistent with a transition between dynamic states of the driven Josephson-vortex lattice (*10*).

# IV. Critical current oscillations

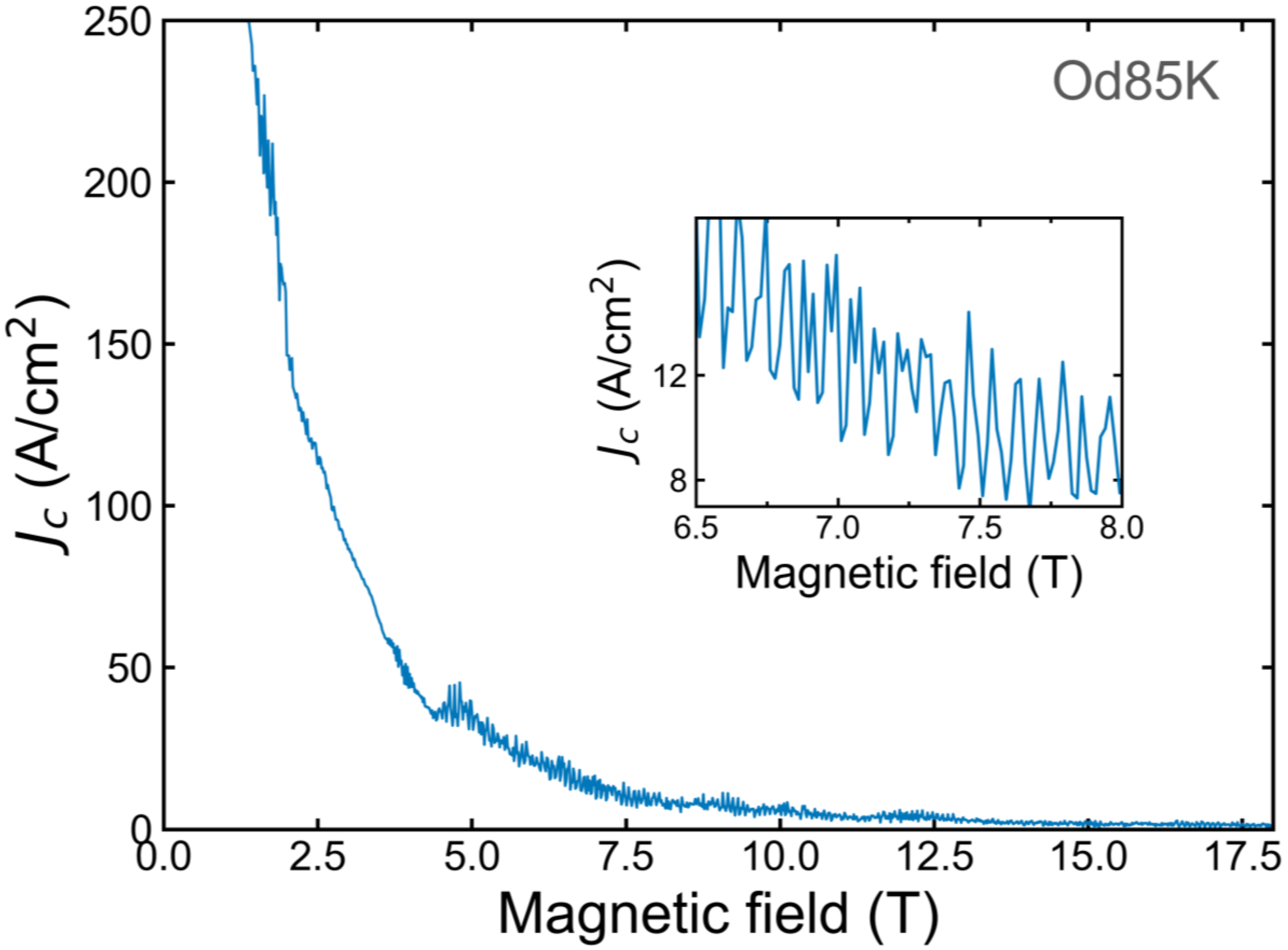

**Fig. S4. Critical current of the vortex lattice.** Critical current density $J_c$ of the device with $T_c$ = 85 K at 2 K in an in-plane field, determined with a 0.5 mV criterion from current–voltage characteristics recorded during the field sweep of Fig. 2C. Inset: detail between 6.5 and 8 T, resolving the oscillations of $J_c$ with field.

The finite critical current of the vortex lattice sets the onset of dissipation in Fig. 2C. At the current of 175 µA there, about 250 A/cm$^2$, the Josephson vortices depin only above 1.4 T, after which $J_c$ decreases steeply with field. Below about 2 T the critical current keeps the resistivity below the dependence of Eq. 1. Equation 1 describes an infinite stack without pinning, whereas in our finite devices pinning clearly plays a dominant role up to high fields. This pinning, most likely at the sample surfaces, prevents an extended linear flux-flow branch from developing before the characteristics bend over (fig. S3).

Once the Josephson-vortex lattice orders, the critical current rises with the onset of the commensurability oscillations, as also reported in $YBa_2Cu_3O_x$ (*12*). At the current of Fig. 2C these oscillations are washed out in the resistance but remain visible in the critical current, consistent with the edge pinning that produces them (*38*).

## V. Quasiparticle conductivity determination

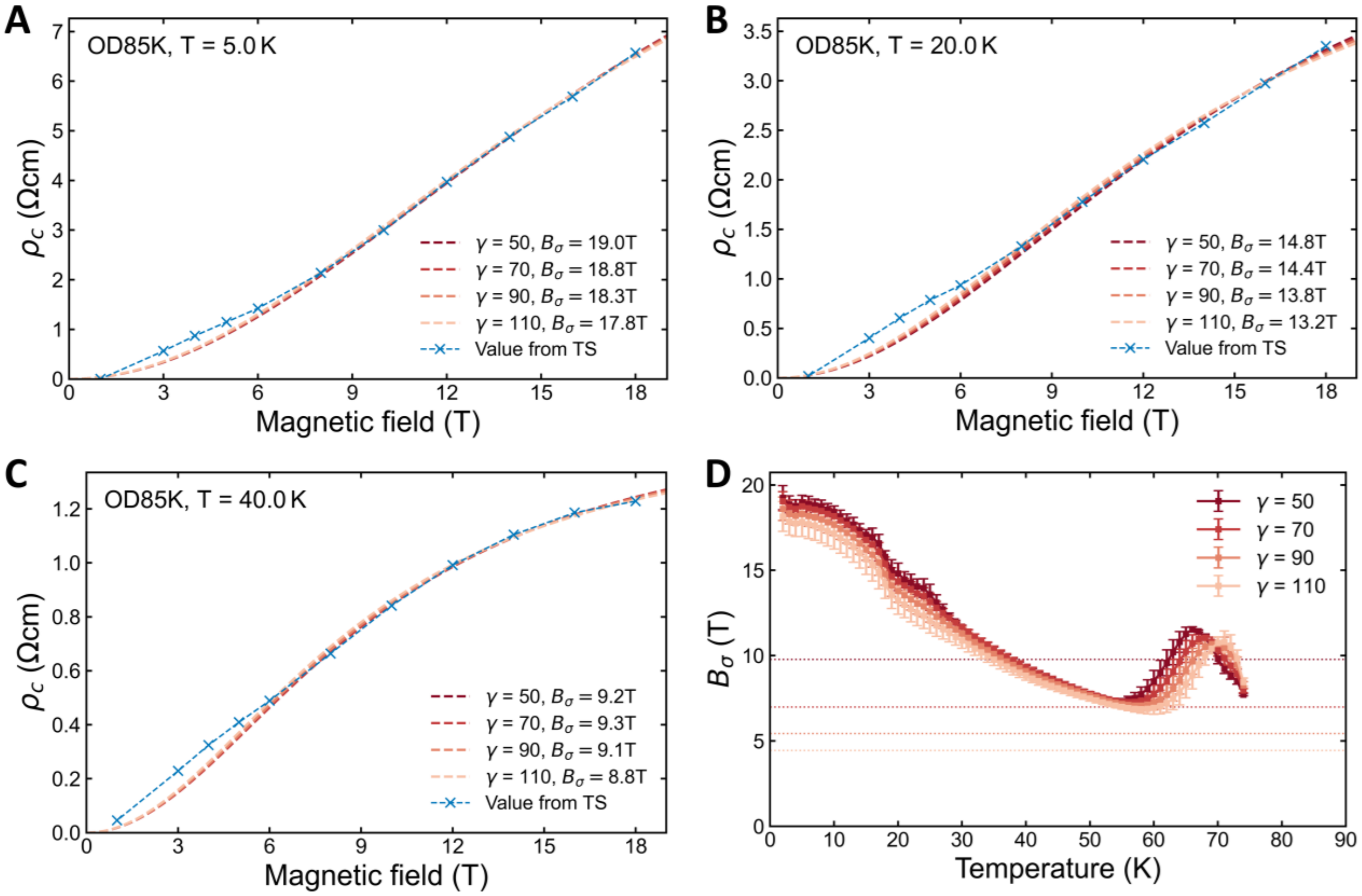

**Fig. S5. Bounding the saturation of the flux-flow resistivity.** (**A–C**) Interlayer resistivity of the device with $T_c$ = 85 K versus in-plane field at 5, 20 and 40 K, taken from temperature sweeps at fixed field (crosses, connected by dotted lines). Dashed lines are fits of Eq. 1, $\rho(B) = \sigma_c^{-1} B^2/(B^2 + B_\sigma^2)$ (*10, 27*), restricted to fields above the crossover field $B_{cr} = \Phi_0/(\pi\gamma s^2)$ for different superconducting anisotropies $\gamma$. (**D**) Half-saturation field $B_\sigma$ versus temperature for the same anisotropies. Dotted lines mark $B_{cr}$ = 9.8, 7.0, 5.4 and 4.4 T ($\gamma$ = 50, 70, 90 and 110).

The interlayer penetration depth gives $\gamma = \lambda_c/\lambda_{ab} \approx 110$ (*30–32*), for which the vortex lattice becomes dense above $B_{cr} \approx 4.4$ T. Torque magnetometry (*56*) and the Josephson plasma edge in the interlayer infrared reflectivity (*35*) give anisotropies of $\gamma \approx$ 50–70, for which the lattice becomes dense only above 7–10 T. The half-saturation field $B_\sigma$, however, changes by about 12% between $\gamma \approx$ 50–110 (D), and does not depend on where the dense regime begins in our fits. We use $\gamma \approx 110$ throughout, as the ratio of the penetration depths is the quantity that defines the Josephson length $\lambda_J = \gamma s$.

At the lowest temperatures, the fits give $B_\sigma \approx 18$ T, the top of our field range. As $B_\sigma$ is the field of half saturation, the resistivity at 18 T has reached only about half of its saturation value, $1/\sigma_c \approx 14\ \Omega$ cm, and full saturation would require fields several times larger. At 40 K, the data bend over above about 12 T (C). This bending need not reflect saturation alone, as the superconducting order parameter weakens progressively at these temperatures. Equation 1 describes an infinite stack without pinning, so deviations are expected in our finite devices. For $\gamma = 110$, $\sigma_{ab} \approx 3 \times 10^4\ (\Omega\ \mathrm{cm})^{-1}$ at the lowest temperatures (Fig. 2D), at or above the normal-state in-plane conductivity and approaching the in-plane microwave conductivity of Tl2201 at comparable frequencies, $\sigma_1 \approx 10^5 \ (\Omega \ \text{cm})^{-1}$ (*57*, *58*).

At 20 K, the resistivity rises almost linearly over the full field range (B), and the fit returns $B_\sigma \approx 13$ T. The curvature of the fitted form is thus largely imposed by the model rather than by any bending of the data.

## VI. Commensurability oscillations in pulsed fields

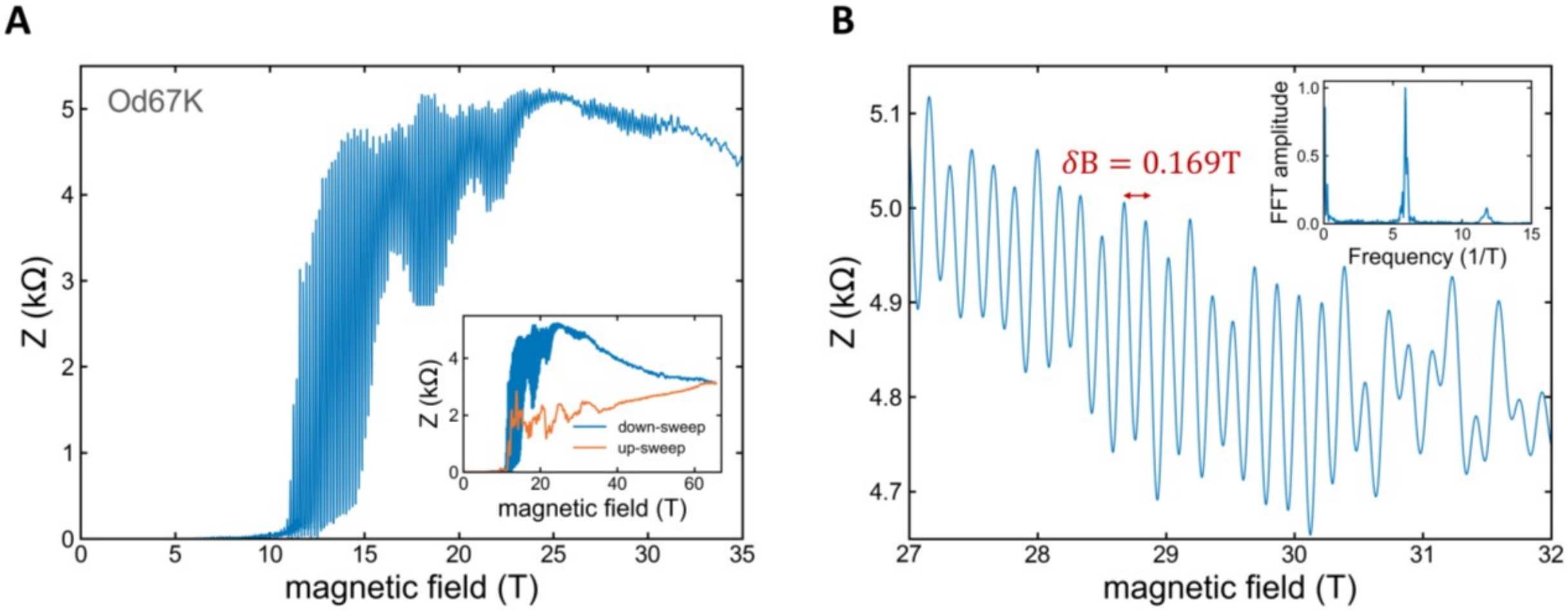

**Fig. S6. Commensurability oscillations in pulsed magnetic fields.** Magnitude of the ac interlayer impedance, $Z = (X^2 + Y^2)^{1/2}$, of the device with $T_c$ = 67 K ($w$ = 5.43 µm) in a pulsed field applied parallel to the $CuO_2$ planes, at 4.2 K with an excitation of 5 µA at 22.51 kHz. (**A**) Down-sweep. Inset: full pulse. (**B**) Detail of the down-sweep between 27 and 32 T. Inset: Fourier transform of the down-sweep between 5 and 35 T.

The small excitation current keeps the vortex lattice pinned at low fields. A signal appears only where the current exceeds the depinning current, and above 10 T the impedance oscillates with nearly full amplitude. The oscillations remain periodic up to about 30 T, beyond which they lose their regularity, while their relative amplitude decreases to a few percent. The Fourier transform yields a single dominant frequency of 5.92 $T^{-1}$, a period of 0.169 T, with only a weak second harmonic. For $w$ = 5.43 µm and $s$ = 11.6 Å this corresponds to 1.03 $\Phi_0$ per two junctions, that is, the addition of one flux quantum per double layer, the periodicity expected for a triangular lattice in which vortices in adjacent junctions are displaced by half a period (*38, 39*). One flux quantum per junction would give a fundamental near 3 $T^{-1}$, where the spectrum shows no peak. The 3% deviation lies within the uncertainty of the effective width: the sidewalls of FIB-milled structures are not perfectly vertical, so the width averaged over the stack can be smaller than the value measured by SEM.

At 22.51 kHz, the kΩ impedance of the device together with the parasitic capacitance of the wiring produces a substantial out-of-phase signal, and the oscillations appear in both components; we therefore show the magnitude. For the same reason, and because residual misalignment and mechanical vibration during the pulse modulate the field orientation about the lock-in angle, the absolute values remain below the dc resistances (Fig. 2A) and are not used to extract resistivities. We use this measurement only for the period, which is fixed by the device geometry and flux quantization. During the up-sweep the field rises much faster, so that too few excitation cycles fall within each oscillation period. The analysis is therefore restricted to the down-sweep.